\documentclass[trackchanges,twocolumn,resetfootnote]{aastex701}

\usepackage{comment}
\usepackage{comment}
\usepackage{subcaption}

\begin{document}

\title{The Galactic Phosphorus Survey. II.\
A Deficiency in Gaia--Enceladus--Sausage Stars
\footnote{Based on observations obtained with the Hobby-Eberly Telescope (HET), which is a joint project of the University of Texas at Austin, the Pennsylvania State University, Ludwig-Maximillians-Universitaet Muenchen, and Georg-August Universitaet Goettingen. The HET is named in honor of its principal benefactors, William P. Hobby and Robert E. Eberly.}}

\author[orcid=0000-0002-7587-7072]{Dionysios Gakis}
\affiliation{Department of Astronomy, The University of Texas at Austin, 2515 Speedway Boulevard, Austin, TX 78712, USA}
\email[show]{dgakis@utexas.edu}  

\author[orcid=0000-0002-1423-2174]{Keith Hawkins} 
\affiliation{Department of Astronomy, The University of Texas at Austin, 2515 Speedway Boulevard, Austin, TX 78712, USA}
\email{keithhawkins@utexas.edu}

\author[orcid=0000-0002-0475-3662]{Zachary G. Maas}
\affiliation{Department of Astronomy, Indiana University, Bloomington, IN 47405, USA}
\email{zmaas@indiana.edu}

\author[orcid=0000-0002-3456-5929]{Christopher Sneden} 
\affiliation{Department of Astronomy, The University of Texas at Austin, 2515 Speedway Boulevard, Austin, TX 78712, USA}
\email{chris@astro.as.utexas.edu}

\author[orcid=0000-0002-2516-1949]{Melike Afşar} 
\affiliation{Department of Astronomy, The University of Texas at Austin, 2515 Speedway Boulevard, Austin, TX 78712, USA}
\affiliation{Department of Astronomy and Space Sciences, Ege University, 35100 Bornova, İzmir, Turkey}
\email{melike.afsar@gmail.com}

\author[orcid=0000-0003-0595-5132]{Natalie R. Hinkel} 
\affiliation{Louisiana State University, Department of Physics and Astronomy, 202 Nicholson Hall, Baton Rouge, LA 70803, USA}
\email{natalie.hinkel@gmail.com}

\author[orcid=0000-0002-9768-2815]{Chenguang Sun} 
\affiliation{Department of Earth and Planetary Sciences, Jackson School of Geosciences, University of Texas at Austin, Austin, TX 78712, USA}
\email{csun@jsg.utexas.edu}

\author{Wenwei Liang} 
\affiliation{Department of Earth and Planetary Sciences, Jackson School of Geosciences, University of Texas at Austin, Austin, TX 78712, USA}
\email{wenweiliang666@utexas.edu}


\begin{abstract}

Phosphorus (P) is a biochemically essential element, yet its cosmic origin remains poorly constrained owing to the scarcity of reliable stellar measurements. Dwarf galaxies provide an important test of P production because their distinct chemical enrichment histories and environments can produce abundance patterns that differ from those of the Milky Way. We present the first homogeneous study of P abundances in stars associated with the Gaia--Enceladus--Sausage (GES) system, compared with an in-situ Milky Way reference sample. Atmospheric parameters are determined through an iterative spectro-photometric approach and P abundances are measured from high-resolution near-infrared spectra using the P~I 10529.52~\AA\ line. We find that GES stars tend to have lower [P/Fe] ratios than the in-situ sample, with differences of approximately $0.2$--$0.5$ dex over the metallicity range where the two populations overlap well ($-1.0 \lesssim \mathrm{[Fe/H]} \lesssim -0.6$). Within the GES population, [P/Fe] generally increases toward lower [Fe/H].
As stellar P abundances set the initial bulk P inventory available to forming rocky planets, these measurements also place constraints on the biological budgets of planets formed in dwarf-galaxy environments. 

\end{abstract}



\section{Introduction}

Phosphorus (P) is a key element in both astrophysics and astrobiology. As one of the essential CHNOPS (carbon, hydrogen, nitrogen, oxygen, phosphorus, and sulfur) elements, it is central to life: forming the structural backbone of genetic material, DNA and RNA \citep{Schlesinger2013}), powering cellular metabolism through ATP \citep{Lehninger2005}, and sustaining ecosystems on Earth \citep{westheimer1987nature}. Despite this, P is the least abundant of the CHNOPS elements in the Solar System \citep{Lodders2020}, and its availability can act as a limiting factor for planetary habitability \citep{Butusov2013}. Because planetary compositions are shaped by the chemistry of their natal stars and protoplanetary disks \citep{Bond2010,Thiabaud2015,HinkelUnterborn2018,Hinkel2020}, the cosmic origin and distribution of P are important for understanding both Galactic chemical evolution and the elemental preconditions for Earth-like life.

Despite its significance, P remains among the least explored elements in stellar spectroscopy. Its atomic lines are rare and intrinsically weak: none are measurable in the optical, the near-UV lines are are affected by blending, particularly at higher metallicities\footnote{Throughout this work, we use “metallicity” as shorthand for the stellar iron abundance, [Fe/H], unless otherwise stated, while recognizing that [Fe/H] does not necessarily trace the abundances of other heavy elements.}, and the near-infrared lines suffer from telluric contamination in addition to being weak. These observational obstacles have restricted reliable abundance measurements to small targeted studies. 

Early high-resolution analyses by \citet{Caffau2011}, \citet{Jacobson2014}, and \citet{Roederer2014} found enhanced [P/Fe] ratios at low metallicity, revealing a declining [P/Fe] trend with increasing [Fe/H]. Subsequent Y- and H-band studies of FGK stars expanded the metallicity range over which this trend has been characterized (\citealp{Caffau2016,Spite2017,Maas2017,Caffau2019,Maas2019,Hawkins2016,Afar2018,BocekTopcu2019,Bocek2020,Sneden2021,Maas2022,Nandakumar2022,Sadakane2022,Jian2025,Catanzaro2025,Ozdemir2025,Matsunaga2026,Gakis2026}). Recent works have also identified a rare population of P-rich ($\mathrm{[P/Fe]}\gtrsim+1.0$) and more moderately P-enhanced stars 
\citep{Masseron2020, Brauner2023, Barbuy2025, Barbuy2025b,Ernandes2026,Camargo2026}, hinting at potentially exotic production channels. 

P is thought to originate primarily in massive stars, produced via neutron capture on silicon during core-collapse supernovae \citep{Woosley1995,Clayton2003}, but current chemical-evolution models require P yields to be a factor of two or three higher to reproduce observations \citep{Cescutti2012}. Because the production and release of P depends on the chemical enrichment history of a galaxy, systems with slower or less efficient enrichment may develop systematically different P abundance patterns from those of the Milky Way. Dwarf galaxies provide a useful testbed for this theory, since their chemical evolution can differ substantially from that of more massive galaxies; the Gaia–Enceladus–Sausage (GES) merger remnant is an excellent application, because its stars trace the chemical evolution of a disrupted dwarf galaxy accreted by the Milky Way \citep{Helmi2018,Belokurov2018,Helmi2020}. The characteristically low [$\alpha$/Fe] ratios in dwarf galaxies indicate slower chemical enrichment than in the Milky Way \citep{Tolstoy2009,Hasselquist2017}, raising the question of whether bio-essential elements such as P are likewise suppressed in such environments, especially since its formation is directly tied to the $\alpha$-element Si.

To date, P abundances have been measured in approximately 1,500 stars across the Galactic disk, halo, and bulge, establishing a general decline in [P/Fe] with increasing [Fe/H] and revealing the existence of a rare population of P-rich stars \citep[e.g.,][]{Masseron2020,Maas2022,Nandakumar2022,Gakis2026}. 
Currently, nearly all spectroscopic studies of P and other elements have been confined to the Milky Way, leaving extragalactic environments unexplored. We use stars from the GES merger remnant as a probe of accreted P abundances. The only previous measurement of P in this population is a single star from \citet{Maas2022}, which appeared under-abundant compared to Milky Way stars at similar metallicity, and motivated this study. 
We present high-resolution spectra taken using the Habitable-zone Planet Finder (HPF; \citealp{Mahadevan2012,Mahadevan2014}) instrument on the Hobby-Eberly Telescope (HET; \citealp{HET1,HET2}) of 35 GES stars (along with a comparison sample of in-situ stars), providing the first dedicated exploration of P in an accreted population. By comparing these accreted abundances with those of in-situ stars, we aim to quantify the relationship between P abundances and metallicity in a dwarf galaxy environment and assess its implications for the chemical prerequisites of life beyond the Milky Way.

The remainder of this paper is organized as follows; in Section \ref{sec:sec2}, we describe the target selection, observational strategy, and data reduction. Section \ref{sec:sec3} outlines the determination of stellar parameters and abundance of P. In Section \ref{sec:sec4}, we present the resulting [P/Fe] trends with [Fe/H] and compare GES and in-situ populations. We discuss broader implications for cosmic habitability in Section \ref{sec:sec4.2}. Section \ref{sec:sec5} summarizes our conclusions.

\section{Sample selection \& Observations}  \label{sec:sec2}

\begin{figure*}
    \centering
    \includegraphics[width=0.49\textwidth]{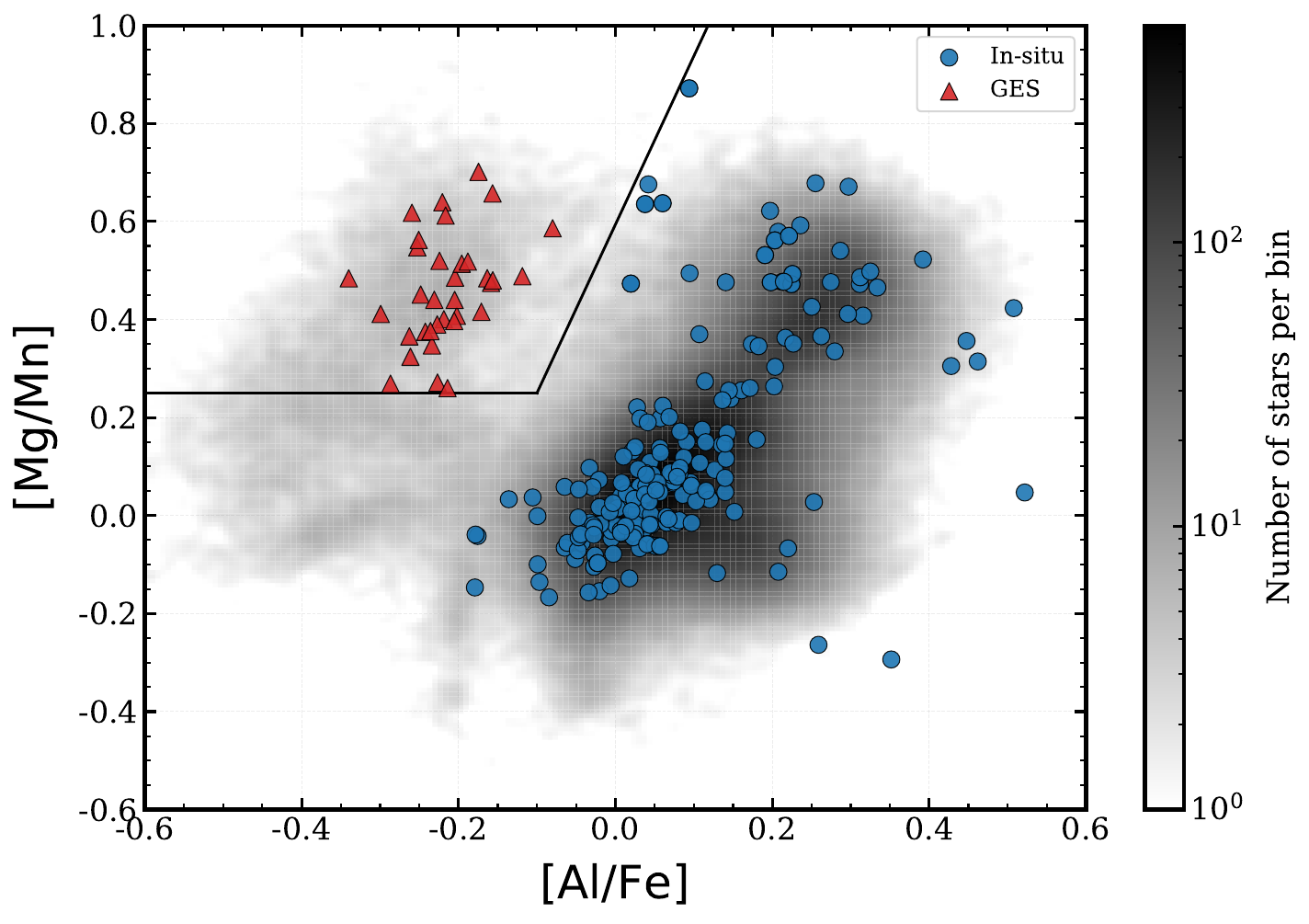}
    \includegraphics[width=0.49\textwidth]{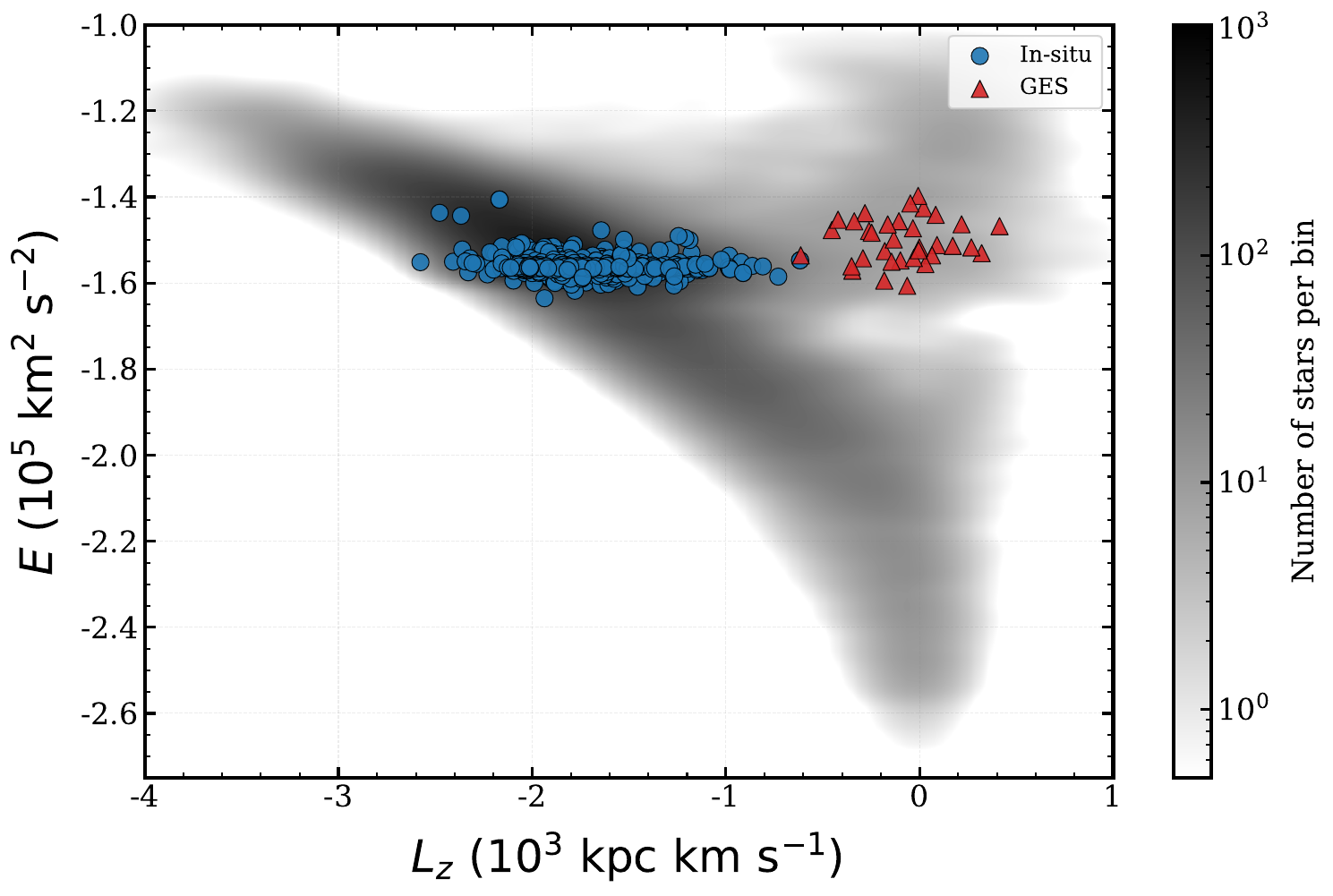}
    \caption{Distribution of our targets, separated into GES (red triangles) and in-situ (blue circles) populations, along with APOGEE field population passing our quality cuts (gray background), in chemical and dynamical planes. \textit{Left:} APOGEE DR17-derived [$\mathrm{Mg/Mn}$] as a function of [$\mathrm{Al/Fe}$] for our final sample. The black solid line marks the separation between in-situ and accreted populations from \citet{Horta2021}. Not all in-situ targets are shown, as a subset lack available APOGEE chemical measurements. The two populations exhibit a clear separation, with GES targets occupying the accreted region of enhanced [$\mathrm{Mg/Mn}$] and lower [$\mathrm{Al/Fe}$], consistent with distinct chemical enrichment histories. \textit{Right:} Orbital energy--angular momentum ($E$--$L_z$) distribution of the same populations. The GES targets occupy the region expected for accreted systems, consistent with the selection criteria of \citet{Naidu2020}, while in-situ targets cluster at lower angular momentum, characteristic of disk-like kinematics.}
    \label{fig:selection}
\end{figure*}

GES is the remnant of a dwarf galaxy with an inferred stellar mass of order $10^8$--$10^9 \ M_\odot$ \citep{Deason2019,Mackereth2020,Feuillet2020,Naidu2021,Carrillo2024}, accreted by the Milky Way approximately 8–11 Gyr ago \citep{Belokurov2018,Helmi2018,Helmi2020}, and represents a key laboratory for studying the chemical evolution of accreted stellar populations \citep[e.g.,][]{Naidu2020,Feuillet2020,Das2020,Buder2022,Johnson2023}. We adopt a chemical approach to identify GES candidates using abundances from the Apache Point Observatory Galactic Evolution Experiment (APOGEE; \citealt{apogeedr17}), combined with dynamical information from the Gaia astrometric mission \citep{GaiaDr3}. We then select targets for HPF observations based on the expected detectability of the P~I 10529.52~\AA\ line.

Our initial GES candidate list was drawn from the seventeenth data release (DR17) of APOGEE. First identified by \citet{Hawkins2015}, the separation between accreted and in-situ stars in the [$\mathrm{Mg/Mn}$]--[$\mathrm{Al/Fe}$] plane has since been empirically shown to distinguish populations with different chemical enrichment histories \citep{Das2020,Horta2021,Carrillo2022,Sanders2025}. We required available APOGEE stellar parameters and Mg, Mn, Al, and Fe abundances, together with \texttt{ASPCAPFLAG}$ \ = 0$ and \texttt{STARFLAG}$ \ = 0$, thereby excluding stars with pipeline warnings affecting the atmospheric parameters, chemical abundances, or spectra. We selected candidate GES stars from the accreted side of the empirical separation defined by \citet{Horta2021}, as shown in the left panel of Figure~\ref{fig:selection}, while noting that some overlap with in-situ populations might be expected \citep[e.g.,][]{Buder2022,Carrillo2024}. The gray background represents APOGEE field stars satisfying the same quality criteria, and the black solid line marks the empirical separation from \citet{Horta2021}. This initial classification was refined using orbital properties derived from Gaia data to reject stars associated with other known substructures and retain stars dynamically consistent with GES.

For the dynamical analysis, we constructed six-dimensional phase-space coordinates using sky positions, proper motions, and radial velocities from Gaia Data Release 3 (DR3). Distances were taken from the \citet{Bailer-Jones2021} Gaia DR3 catalog, adopting the photogeometric estimate when available and otherwise using the geometric estimate. We transformed the data into a Galactocentric reference frame using the \texttt{astropy} framework \citep{2013A&A...558A..33A,2018AJ....156..123A,2022ApJ...935..167A}, adopting the right-handed coordinate convention of \citet{Johnson1987}, in which prograde orbits have $L_z < 0$. We adopted a solar cylindrical Galactocentric position of $R_\odot = 8.122$ kpc \citep{Gravity2018} and $Z_\odot = 20.8$ pc \citep{BennettBovy2019}, and a total solar Galactocentric velocity of $(v_{x,\odot},v_{y,\odot},v_{z,\odot})=(12.9,245.6,7.78)$ km s$^{-1}$ \citep{Drimmel2018}.

Stellar orbits were integrated using the \texttt{gala} package \citep{gala} within a standard multi-component \texttt{MilkyWayPotential} model, following the methodology of \citet{Naidu2020}. Orbits were computed with time steps of 1 Myr over a total integration time of 25 Gyr. From these orbits, we derived orbital properties including the energy ($E$), angular momentum components ($L_x$, $L_y$, and $L_z$), and eccentricity ($e$), which were used to identify known dynamical substructures. Following \citet{Naidu2020}, stars were classified as GES candidates if they were not associated with other known substructures (e.g., Thamnos) and were on highly radial orbits, with $e \ge 0.7$. This selection retains stars on the strongly radial, low-angular-momentum orbits characteristic of GES. The resulting $E$--$L_z$ distribution is shown in the right panel of Figure~\ref{fig:selection}, with the gray background representing APOGEE field stars that satisfy our initial APOGEE quality criteria. The GES targets preferentially occupy the region of low absolute angular momentum expected for highly radial accreted orbits, whereas the in-situ targets generally have lower orbital energies and more strongly prograde angular momenta.

Following the combined APOGEE chemical and Gaia dynamical selection, 35 GES candidates were selected for HPF observations based on observability, brightness, and the expected detectability of the P~I 10529.52~\AA\ line. These targets are shown as red triangles in Figure~\ref{fig:selection}. The final GES sample includes HIP100792, flagged as a GES candidate by \citet{Maas2022}, which we verified also satisfies our chemical and dynamical selection criteria described above. The chemical properties, as well as the orbital properties, including $L_x$, $L_y$, $L_z$, $E$, and $e$, of the GES sample are listed in Table~\ref{table::chemical_dynamical_properties}.

The in-situ comparison sample was constructed primarily from stars analyzed in \citet{Gakis2026}. From this parent sample, we removed objects that satisfy the GES dynamical criteria. 
We also observed 19 additional in-situ targets selected to be dynamically consistent with disk-like or in-situ halo populations and to lie outside the GES region in both chemical and dynamical spaces. These additional targets were selected to extend the metallicity coverage of the in-situ reference sample toward lower [Fe/H], improving the overlap with the GES population and enabling comparisons at similar metallicities. The in-situ stars are shown as blue circles in Figure~\ref{fig:selection}; not all appear in the chemical abundance panel because a subset lack the required APOGEE measurements. Their chemical and dynamical properties are included together with those of the GES sample in Table~\ref{table::chemical_dynamical_properties}. All stars in the final sample, including GES targets and the in-situ comparison sample, are analyzed homogeneously within the same framework, as described in Section~\ref{sec:sec3}.

P abundances were measured from the weak P~I line at 10529.52~\AA, which requires high-resolution Y-band spectroscopy. For this purpose we employed HPF, a fiber-fed, near-infrared echelle spectrograph on HET \citep{HET1,HET2}, covering $0.8$--$1.3~\mu$m at a resolving power of $R \approx 50{,}000$ \citep{Mahadevan2012,Mahadevan2014}. While APOGEE has provided atmospheric parameters and abundances for many of our targets, its spectral resolution is insufficient for reliable P measurements \citep{Johnson2020}. The two P~I lines present in the APOGEE spectra, at 15711 and 16483~\AA, are weak, blended with molecular features, in some cases located near spectral order gaps, and often affected by telluric contamination \citep{Hawkins2016,apogeedr16}, leading to large uncertainties or missing values. HPF, with its higher resolution and Y-band coverage, allows more robust measurements of the 10529.52~\AA\ feature. Previous work has demonstrated its ability to deliver precise P abundances \citep{Sneden2021,Maas2022,Gakis2026}, with this line largely free of telluric contamination and well resolved from nearby CN and Ni~I features, as confirmed by inspection of the Arcturus atlas \citep{Hinkle1995}. The P I feature in the Y-band does fall close to two sky emission features, hence unfavorable barycentric velocities can occasionally cause overlap; in such cases, stars were re-observed at different epochs to shift the stellar line away from contamination. Several Fe~I lines are also present within HPF’s coverage, allowing metallicities to be derived or confirmed alongside the P measurements.


A summary of the observed targets is provided in Table~\ref{table::observations1}, listing the 2MASS source identifiers, equatorial coordinates (RA, DEC), Gaia $G$-band and 2MASS $J$-band apparent magnitudes with their associated uncertainties, and Gaia DR3 parallaxes with corresponding uncertainties. Observations were conducted over multiple observing semesters spanning 2020--2026. All spectra were reduced with the \texttt{Goldilocks} pipeline\footnote{\url{https://github.com/grzeimann/Goldilocks_Documentation}}, which applies bias removal using reference pixels located along the detector edges, non-linearity corrections, scattered light subtraction, flat-fielding, order extraction, and wavelength calibration \citep{Ninan2018}. The final data products include the wavelength-calibrated target spectrum, associated sky spectrum, and per-pixel uncertainties. No telluric correction was applied, to avoid introducing residuals near weak absorption features such as the P~I line. Previous studies have demonstrated that spectra reduced with the \texttt{Goldilocks} pipeline yield accurate and precise stellar abundance measurements (e.g., \citealp{Sneden2021,Maas2022,Gakis2026}).

Each spectrum was subsequently processed with the \texttt{muler} package\footnote{\url{https://github.com/OttoStruve/muler}}. For each HPF order, we removed non-finite pixels, applied sky subtraction and deblazing, trimmed the order edges, and performed an initial normalization, followed by an additional continuum correction using a localized 90th-percentile filter. Radial velocities were determined for each individual exposure by cross-correlation against a synthetic high-resolution template computed at representative median atmospheric parameters of $T_{\rm eff}=4900$~K, $\log g=2.2$, and $[\mathrm{Fe/H}]=-1.0$, using \texttt{iSpec} \citep{Blanco-Cuaresma2014,Blanco-Cuaresma2019}; each exposure was then shifted to the stellar rest frame. For stars with available catalog measurements, the derived radial velocities differ from the APOGEE DR17 and Gaia DR3 values by median offsets of 0.19 and 0.31~km~s$^{-1}$, with standard deviations of 3.90 and 2.62~km~s$^{-1}$, respectively, where the differences are defined as HPF minus catalog value. For targets with multiple visits, the rest-frame spectra were combined through inverse-variance weighted stacking to produce the final high-S/N spectrum, while for single-visit targets the processed rest-frame spectrum was used as the final spectrum. S/N per pixel was estimated from the final normalized spectra near the P~I feature as the mean flux divided by the pixel-to-pixel standard deviation in two nearby continuum windows, 10519--10522~\AA\ and 10537--10540~\AA. These values are reported in Table~\ref{table::observations1}.

\setlength{\tabcolsep}{2pt}
\begin{deluxetable*}{@{}c c c c c c c c c c c c c c c@{}}
\tablewidth{0pt}
\tabletypesize{\scriptsize}
\tablecaption{Chemical and Dynamical Properties
\label{table::chemical_dynamical_properties}}
\tablehead{
\colhead{Name} &
\colhead{$[{\rm Fe/H}]$} &
\colhead{$\sigma \ {[{\rm Fe/H}]}$} &
\colhead{$[{\rm Mg/Fe}]$} &
\colhead{$\sigma \ {[{\rm Mg/Fe}]}$} &
\colhead{$[{\rm Mn/Fe}]$} &
\colhead{$\sigma \ {[{\rm Mn/Fe}]}$} &
\colhead{$[{\rm Al/Fe}]$} &
\colhead{$\sigma \ {[{\rm Al/Fe}]}$} &
\colhead{$L_x$} &
\colhead{$L_y$} &
\colhead{$L_z$} &
\colhead{$E$} &
\colhead{$e$} &
\colhead{Population} \\
\colhead{} &
\colhead{(dex)} &
\colhead{(dex)} &
\colhead{(dex)} &
\colhead{(dex)} &
\colhead{(dex)} &
\colhead{(dex)} &
\colhead{(dex)} &
\colhead{(dex)} &
\colhead{($10^3$ kpc km s$^{-1}$)} &
\colhead{($10^3$ kpc km s$^{-1}$)} &
\colhead{($10^3$ kpc km s$^{-1}$)} &
\colhead{($10^5$ km$^2$ s$^{-2}$)} &
\colhead{} &
\colhead{}
}
\startdata
2MASS J13251080+2900003 & -0.957 & 0.011 & 0.123 & 0.017 & -0.252 & 0.024 & -0.242 & 0.023 & -0.086 & -0.278 & -0.106 & -1.456 & 0.943 & GES \\
2MASS J16580777+5950134 & -1.058 & 0.013 & 0.202 & 0.022 & -0.284 & 0.031 & -0.204 & 0.030 & 0.016 & 0.232 & -0.282 & -1.438 & 0.889 & GES \\
2MASS J16224427+4010139 & -0.871 & 0.010 & 0.107 & 0.019 & -0.241 & 0.028 & -0.234 & 0.026 & 0.057 & 0.660 & -0.346 & -1.571 & 0.796 & GES \\
2MASS J16441181+2850213 & -0.661 & 0.013 & 0.070 & 0.020 & -0.202 & 0.028 & -0.227 & 0.032 & 0.187 & 0.048 & 0.090 & -1.512 & 0.944 & GES \\
2MASS J06145350+4310216 & -0.627 & 0.008 & -0.029 & 0.015 & -0.298 & 0.020 & -0.287 & 0.021 & 0.008 & 0.167 & 0.021 & -1.426 & 1.000 & GES \\
$\ldots$ & $\ldots$ & $\ldots$ & $\ldots$ & $\ldots$ & $\ldots$ & $\ldots$ & $\ldots$ & $\ldots$ & $\ldots$ & $\ldots$ & $\ldots$ & $\ldots$ & $\ldots$ & $\ldots$ \\
\enddata
\tablecomments{(This table is available in its entirety in machine-readable form.)}
\end{deluxetable*}

\section{Atmospheric parameters \& abundances} \label{sec:sec3}

Atmospheric parameters and abundances are derived using the iterative spectro-photometric methodology described in detail in \citet{Gakis2026}. In short, the effective temperature ($T_{\mathrm{eff}}$) is determined from empirical color--$T_{\mathrm{eff}}$--$[\mathrm{Fe/H}]$ relations \citep{Mucciarelli2021}. The surface gravity ($\log g$) is constrained through fundamental relations using the adopted Gaia-based distance to infer the absolute, extinction-corrected $K_s$-band luminosity, following the GALAH DR4 methodology (Section 5 of \citealp{GalahDR4}). The microturbulent velocity ($\xi$) is prescribed from empirical calibrations as a function of the inferred $T_{\mathrm{eff}}$ and $\log g$ \citep{bacchus,APOGEEDR13}. The metallicity ($[\mathrm{Fe}/\mathrm{H}]$) and projected rotational velocity ($v\sin i$) are then refined through spectral fitting of selected Fe I lines in the HPF Y-band (Table 1 of \citet{Gakis2026}). The photometric and spectroscopic steps are iterated until convergence.

For P abundance measurements, following \citet{Gakis2026}, synthetic spectra were first generated at the adopted stellar parameters over a range of abundances for the element of interest. These models were used to identify local pseudo-continuum regions around each diagnostic line, to which a sigma-clipped first-order polynomial was fitted. The observed spectra were then normalized by this local linear continuum, and abundances were determined through $\chi^2$ fitting of the synthetic spectra to the observed features. 
To quantify the fitting uncertainty, we defined a likelihood from the pixel-by-pixel flux residuals within the fitting region, weighted by the corresponding flux uncertainties, and combined it with a flat prior on abundance. The resulting posterior probability distribution was sampled with Markov Chain Monte Carlo (MCMC), and its median and 68\% credible interval were adopted as the abundance and uncertainty, respectively. Parameter-sensitivity uncertainties were assessed by perturbing the stellar parameters within their errors and propagating the resulting changes in the derived abundances. 
In cases where the fit was not constraining, we reported upper limits on [P/Fe], defined as the largest abundance ratio above the best-fit value satisfying $\chi^2-\chi^2_{\min}=3.84$, corresponding to a 95\% confidence threshold. Such cases include grid-edge solutions, broad or flat posteriors, monotonic $\chi^2$ trends, poor fits, or otherwise non-significant line detections \citep{Gakis2026}. The final abundances were normalized to the solar abundance scale of \citet{Asplund2009}.

Table~\ref{table::params_abuns1} lists the derived atmospheric parameters ($T_{\rm eff}$, $\log g$, [Fe/H], $\xi$, and $v\sin i$), together with the P abundances [P/Fe] or upper limits and their uncertainties. The quoted parameter uncertainties are internal to the adopted methodology and may underestimate the total uncertainty to some extent, as they do not fully capture all systematic effects. The comparison in-situ sample of \citet{Gakis2026}, which extends the low-metallicity coverage, was reduced and analyzed with the same procedure adopted here; its atmospheric parameters and P abundances are presented in that work. This ensures that the combined dataset is placed on a uniform abundance scale.

\begin{figure*}
    \centering
    \includegraphics[width=\textwidth]{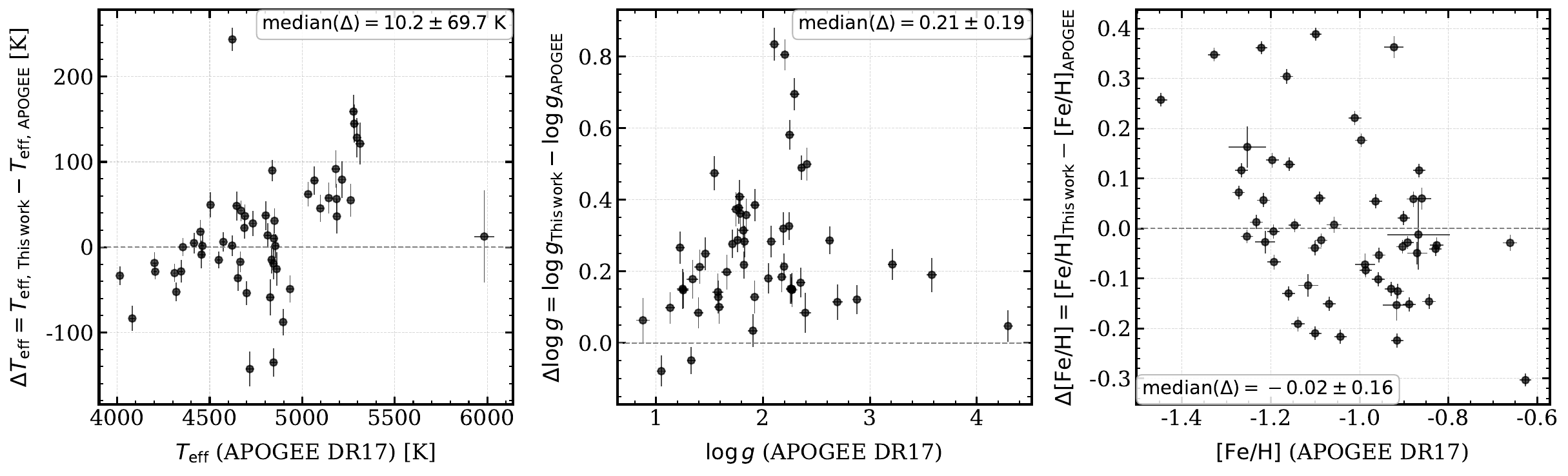}
    \caption{Residuals between the atmospheric parameters derived in this work and the corresponding APOGEE DR17 measurements for stars in our sample with available APOGEE data, plotted against the APOGEE DR17 parameters. Error bars represent the uncertainties from this work and APOGEE DR17 added in quadrature. The annotation indicates the median offset and the standard deviation of the scatter.
    }
    \label{fig:comparison_apogee}
\end{figure*}

As an external consistency check, Figure~\ref{fig:comparison_apogee} compares our atmospheric parameters to APOGEE DR17 by plotting the residuals $\Delta T_{\rm eff}$, $\Delta\log g$, and $\Delta[\mathrm{Fe/H}]$ (this work minus APOGEE) as a function of the corresponding APOGEE values. We summarize each distribution by reporting the median offset and standard deviation of the residuals. 
The $T_{\rm eff}$ values show a negligible overall systematic offset, with a median difference of $+10$ K and a scatter of $\sim70$ K. However, the residuals exhibit a temperature-dependent trend, becoming increasingly positive toward higher $T_{\rm eff}$. This behavior may reflect differences between the photometric temperature scale adopted in this work and the APOGEE DR17 temperature calibration. Our $\log g$ values are systematically higher than the APOGEE values, with a median offset of $0.21$ dex and a scatter of $\sim0.19$ dex. The [Fe/H] values show a small negative offset, with a median $\Delta[\mathrm{Fe/H}] = -0.02$ dex and a dispersion of $\sim0.16$ dex, with no clear metallicity-dependent trend across the sampled range. Overall, the residuals remain small compared to typical spectroscopic uncertainties \citep[e.g.,][]{Blanco-Cuaresma2014,Hinkel2016,Johnson2020} and do not display strong parameter-dependent behavior. These comparisons support the robustness of our adopted methodology and confirm that any systematic differences relative to APOGEE are minor and well within expected cross-survey variations. 

\begin{figure*}
    \centering
    \includegraphics[width=0.8\textwidth]{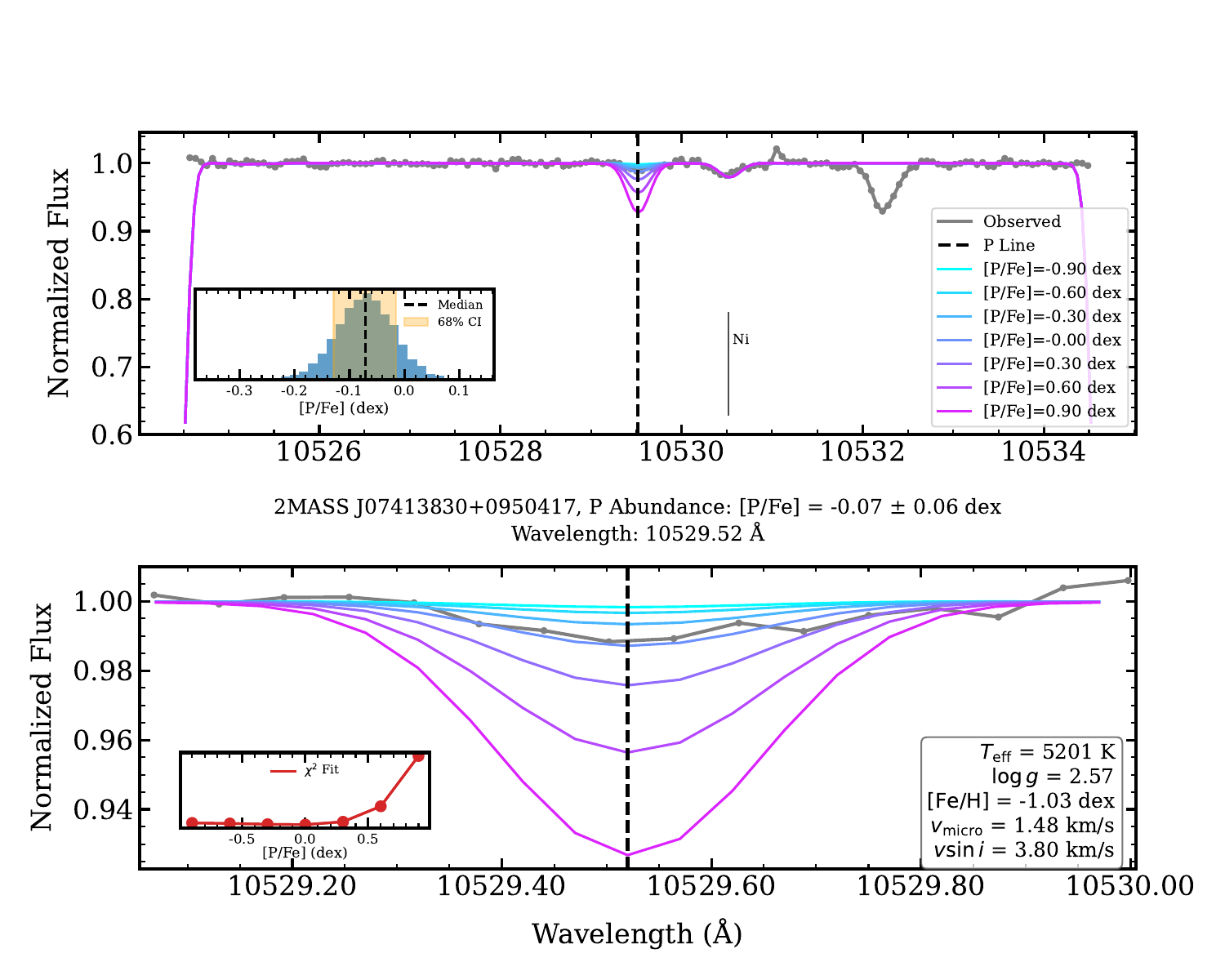}
    \caption{Example determination of the P abundance from the P~I 10529.52~\AA\ line for the GES star 2MASS J07413830+0950417. The top panel presents the observed spectrum in gray together with synthetic spectra calculated over a range of [P/Fe] values, shown as colored curves separated by 0.30 dex. The vertical dashed line marks the center of the P~I feature, and the nearby Ni feature is also labeled. The bottom panel provides a magnified view of the fitting region around the P line. The inset in the top panel shows the posterior distribution from the MCMC analysis, with the median and 68\% credible interval indicated, whereas the inset in the bottom panel displays the corresponding $\chi^2$ variation with [P/Fe]. The stellar parameters adopted in the fit are listed in the lower-right corner.
    }
    \label{fig:example_fit}
\end{figure*}

P abundances were determined using the P I line at 10529.524~\AA\ ($\chi = 6.949$~eV, $\log(gf) = 0.240$; \citealp{Berzinsh1997}), adopting atomic data from \texttt{linemake} \citep{linemake}. An example abundance determination for the GES star 2MASS J07413830+0950417 is shown in Figure~\ref{fig:example_fit}. The top panel compares the observed spectrum with synthetic spectra spanning a range of [P/Fe] values in steps of 0.30 dex and identifies the P I line center and nearby features, including Ni. The bottom panel provides a closer view of the P-line fitting region. The insets show the MCMC posterior, with its median and 68\% credible interval, and the corresponding $\chi^2$ curve as a function of [P/Fe], while the adopted stellar parameters are also listed. The P I feature is intrinsically weak, with typical line depths of only $\sim$1--a few percent of the continuum in our spectra. 
All individual fits were visually inspected to ensure reliability. We excluded cases where the S/N was insufficient for a robust abundance determination, or where the P I feature was compromised by cosmic-ray hits, sky emission residuals, or other spectral artifacts. After this quality control, the remaining upper limits predominantly reflect intrinsically weak or undetectable P I lines rather than issues. Given the intrinsic weakness of the 10529.52~\AA\ transition at low P abundance, these upper limits therefore likely correspond to genuinely low [P/Fe] values. In the final sample, the GES population comprises 25 detections and 10 upper limits in [P/Fe].


\begin{deluxetable*}{c c c c c c c c c c}
\tablewidth{0pt} 
\tabletypesize{\footnotesize}
\tablecaption{Observation summary \label{table::observations1}} 
\tablehead{
\colhead{Name} & \colhead{RA} & \colhead{DEC} & 
\colhead{G} & \colhead{$\sigma$ G} & 
\colhead{J} & \colhead{$\sigma$ J} & 
\colhead{$\pi$} & \colhead{$\sigma \ \pi$} & \colhead{S/N} \\
\colhead{} & \colhead{(deg)} & \colhead{(deg)} & 
\colhead{(mag)} & \colhead{(mag)} & 
\colhead{(mag)} & \colhead{(mag)} & 
\colhead{(mas)} & \colhead{(mas)} & \colhead{(pix$^{-1}$)}
}
\startdata
2MASS J13251080+2900003 & 201.295010 & 29.000099 & 11.901 & 0.003 & 9.985 & 0.026 & 0.17 & 0.016 & 132 \\
2MASS J16580777+5950134 & 254.532381 & 59.837074 & 12.220 & 0.003 & 10.335 & 0.021 & 0.16 & 0.011 & 121 \\
2MASS J16224427+4010139 & 245.684483 & 40.170528 & 12.388 & 0.003 & 10.874 & 0.021 & 0.40 & 0.011 & 100 \\
2MASS J16441181+2850213 & 251.049226 & 28.839258 & 10.987 & 0.003 & 12.758 & 0.021 & 0.11 & 0.012 & 124 \\
2MASS J06145350+4310216 & 93.722953 & 43.172688 & 11.445 & 0.003 & 13.123 & 0.025 & 0.37 & 0.014 & 157 \\
2MASS J15411082+4641052 & 235.295099 & 46.684792 & 11.087 & 0.003 & 9.324 & 0.020 & 0.29 & 0.012 & 197 \\
2MASS J11260646+5141177 & 171.526933 & 51.688267 & 10.886 & 0.003 & 9.649 & 0.027 & 2.20 & 0.014 & 142 \\
2MASS J17105472+3011293 & 257.728001 & 30.191481 & 10.402 & 0.003 & 8.809 & 0.026 & 0.46 & 0.010 & 97 \\
2MASS J12364724+4502213 & 189.196834 & 45.039261 & 11.518 & 0.003 & 9.770 & 0.023 & 0.29 & 0.023 & 180 \\
2MASS J12360124+3712441 & 189.005199 & 37.212269 & 11.078 & 0.003 & 9.905 & 0.022 & 2.30 & 0.045 & 168 \\
2MASS J05232817+0232569 & 80.867397 & 2.549163 & 11.769 & 0.003 & 10.113 & 0.027 & 0.59 & 0.018 & 134 \\
2MASS J15541570+2613257 & 238.565429 & 26.223820 & 10.001 & 0.003 & 11.332 & 0.022 & 0.50 & 0.026 & 197 \\
2MASS J10014456+2603279 & 150.435672 & 26.057775 & 12.424 & 0.003 & 10.961 & 0.022 & 0.42 & 0.031 & 65 \\
2MASS J12231131+2534050 & 185.797133 & 25.568077 & 12.278 & 0.003 & 10.430 & 0.018 & 0.13 & 0.020 & 161 \\
2MASS J12030299+1835113 & 180.762462 & 18.586483 & 11.202 & 0.003 & 9.592 & 0.022 & 0.53 & 0.018 & 115 \\
2MASS J15084730+4645268 & 227.197096 & 46.757462 & 12.136 & 0.003 & 10.786 & 0.020 & 0.58 & 0.010 & 139 \\
2MASS J11525452+0537074 & 178.227204 & 5.618731 & 12.441 & 0.003 & 10.738 & 0.026 & 0.16 & 0.015 & 71 \\
2MASS J11064160+4747350 & 166.673359 & 47.793060 & 10.632 & 0.003 & 8.809 & 0.029 & 0.39 & 0.017 & 136 \\
2MASS J16450022+6038175 & 251.250919 & 60.638199 & 12.759 & 0.003 & 11.191 & 0.024 & 0.33 & 0.012 & 177 \\
2MASS J11500463+5148330 & 177.519328 & 51.809177 & 12.437 & 0.003 & 10.968 & 0.023 & 0.41 & 0.012 & 117 \\
2MASS J16032582+4458437 & 240.857595 & 44.978813 & 11.923 & 0.003 & 10.097 & 0.023 & 0.17 & 0.0098 & 102 \\
2MASS J11061571+5048520 & 166.565492 & 50.814472 & 12.320 & 0.003 & 10.736 & 0.020 & 0.34 & 0.016 & 169 \\
2MASS J07413830+0950417 & 115.409601 & 9.844929 & 11.500 & 0.003 & 10.197 & 0.027 & 0.44 & 0.015 & 324 \\
2MASS J11452951+2531284 & 176.372986 & 25.524565 & 11.438 & 0.003 & 10.185 & 0.023 & 0.56 & 0.020 & 136 \\
2MASS J13593613+4231356 & 209.900561 & 42.526562 & 10.933 & 0.003 & 9.482 & 0.022 & 0.44 & 0.020 & 148 \\
2MASS J13105608+3153249 & 197.733682 & 31.890266 & 12.017 & 0.003 & 10.387 & 0.019 & 0.24 & 0.015 & 145 \\
2MASS J08165247+1653364 & 124.218644 & 16.893459 & 11.226 & 0.003 & 9.691 & 0.024 & 0.48 & 0.024 & 132 \\
2MASS J08143249+5508193 & 123.635375 & 55.138695 & 12.082 & 0.003 & 10.499 & 0.023 & 0.40 & 0.012 & 195 \\
2MASS J13443853+3758546 & 206.160548 & 37.981857 & 10.111 & 0.003 & 8.420 & 0.024 & 0.59 & 0.013 & 140 \\
2MASS J13020002+2649543 & 195.500115 & 26.83176 & 11.764 & 0.003 & 10.317 & 0.020 & 0.50 & 0.031 & 137 \\
2MASS J09422004+3821054 & 145.583511 & 38.351509 & 9.383 & 0.003 & 8.042 & 0.018 & 2.20 & 0.019 & 175 \\
2MASS J08003425+4902446 & 120.142744 & 49.045742 & 10.842 & 0.003 & 9.495 & 0.025 & 1.40 & 0.014 & 215 \\
2MASS J07074390+6926207 & 106.932957 & 69.439087 & 9.761 & 0.003 & 8.217 & 0.035 & 1.10 & 0.012 & 111 \\
2MASS J11443576+2532116 & 176.148774 & 25.536577 & 10.228 & 0.003 & 9.290 & 0.018 & 6.90 & 0.027 & 307 \\
2MASS J05363020+2342362 & 84.125857 & 23.710079 & 10.397 & 0.003 & 8.257 & 0.027 & 0.86 & 0.018 & 295 \\
2MASS J19001443+4836496 & 285.060144 & 48.613789 & 10.802 & 0.003 & 9.526 & 0.022 & 0.93 & 0.013 & 245 \\
MASS J00503320+0201150 & 12.638371 & 2.020860 & 10.086 & 0.003 & 8.596 & 0.023 & 1.22 & 0.020 & 239  \\
2MASS J02504228+3947122 & 42.676252 & 39.786753 & 10.405 & 0.003 & 8.220 & 0.021 & 0.27 & 0.017 & 176  \\
2MASS J18501537+4431571 & 282.564068 & 44.532539 & 10.517 & 0.003 & 9.013 & 0.039 & 0.55 & 0.011 & 199  \\
2MASS J19574438+6832333 & 299.434968 & 68.542588 & 10.820 & 0.003 & 8.978 & 0.030 & 0.65 & 0.010 & 196  \\
2MASS J22301231+0050124 & 337.551264 & 0.836798 & 10.093 & 0.003 & 8.277 & 0.029 & 0.51 & 0.015 & 273  \\
2MASS J22593423+1356192 & 344.892637 & 13.938677 & 11.049 & 0.003 & 9.433 & 0.022 & 0.53 & 0.021 & 182  \\
2MASS J23025061-0452242 & 345.710930 & -4.873343 & 11.505 & 0.003 & 10.258 & 0.022 & 0.66 & 0.019 & 338  \\
2MASS J23052144-0636283 & 346.339374 & -6.607946 & 9.931 & 0.003 & 8.284 & 0.019 & 0.88 & 0.016 & 171  \\
2MASS J19144986+3923282 & 288.707802 & 39.391186 & 10.179 & 0.003 & 8.089 & 0.026 & 0.50 & 0.012 & 285  \\
2MASS J18002076+6230018 & 270.086577 & 62.500494 & 9.937 & 0.003 & 8.598 & 0.019 & 1.31 & 0.012 & 185  \\
2MASS J21315463+0102038 & 322.977648 & 1.034360 & 10.492 & 0.003 & 8.303 & 0.021 & 0.31 & 0.015 & 191  \\
2MASS J21393291-0719329 & 324.887139 & -7.325821 & 10.114 & 0.003 & 8.932 & 0.024 & 1.28 & 0.023 & 316  \\
2MASS J21522027-0759285 & 328.084507 & -7.991273 & 10.469 & 0.003 & 8.796 & 0.027 & 0.70 & 0.022 & 164  \\
2MASS J23054800-0645383 & 346.450019 & -6.760651 & 11.046 & 0.003 & 9.464 & 0.025 & 0.44 & 0.018 & 239  \\
2MASS J23182097+3506090 & 349.587404 & 35.102545 & 9.910 & 0.003 & 8.181 & 0.023 & 1.01 & 0.015 & 206  \\
2MASS J03201313-0811175 & 50.054728 & -8.188200 & 10.775 & 0.003 & 9.048 & 0.029 & 0.70 & 0.016 & 168  \\
2MASS J03541229+0922331 & 58.551241 & 9.375849 & 11.486 & 0.003 & 10.061 & 0.022 & 0.75 & 0.026 & 159  \\
\enddata
\tablecomments{The first 34 entries correspond to GES targets, while the final 19 entries correspond to in-situ targets. Sources of photometry and parallax: J magnitudes from 2MASS \citep{2MASS:2003,2MASS:2006}; G magnitudes and $\pi$ from Gaia DR3 \citep{Gaia, GaiaDr3}.}
\end{deluxetable*}

\begin{figure*}
    \centering
    \includegraphics[width=0.49\textwidth]{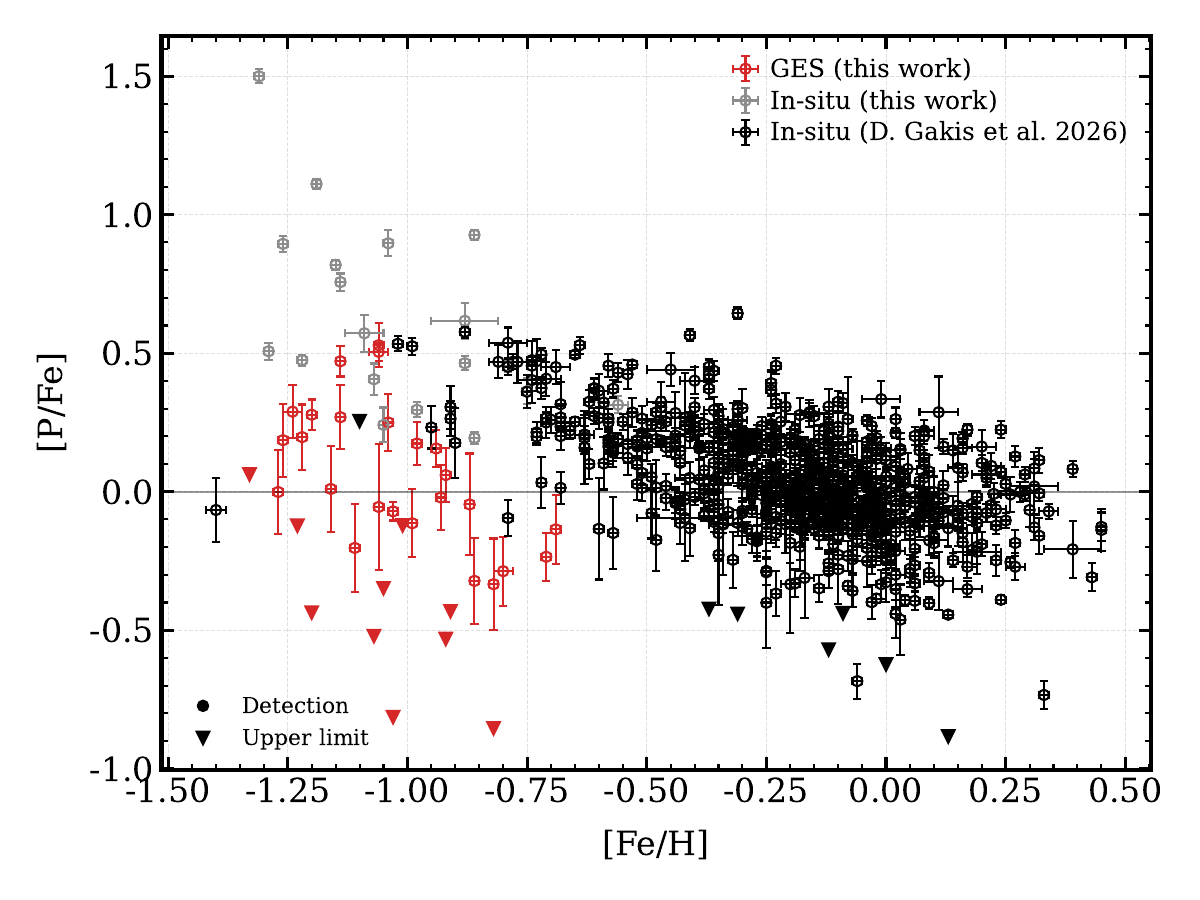}
    \includegraphics[width=0.49\textwidth]{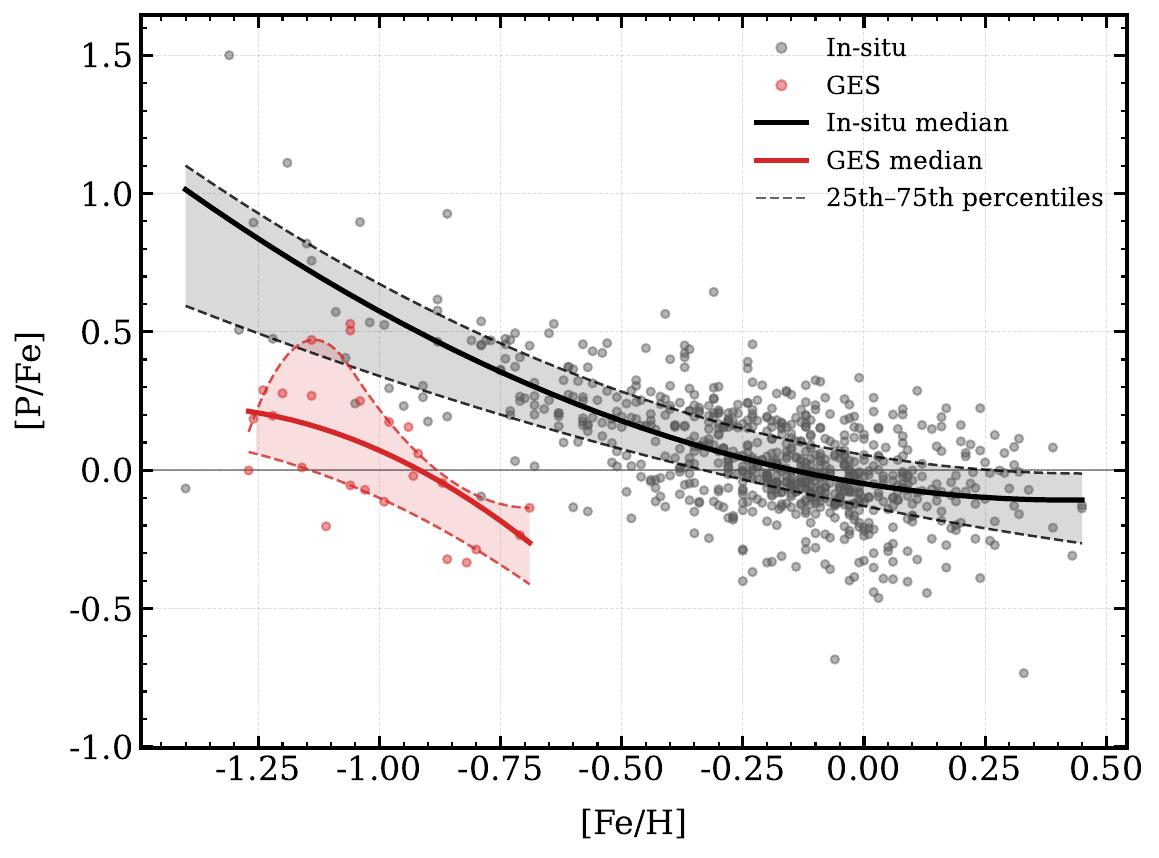}
    \caption{
    \textit{Left:} [P/Fe] as a function of [Fe/H] from the P~I 10529.52~\AA\ line. Circles indicate abundance detections and downward-pointing triangles denote upper limits. Black and gray symbols represent in-situ stars from \citet{Gakis2026} and this work, respectively, while red symbols correspond to GES stars. Error bars reflect measurement uncertainties. \textit{Right:} COBS quantile regression of [P/Fe] as a function of [Fe/H] for the in-situ (black) and GES (red) populations, using detections only. Solid curves represent the median trends, while dashed curves and shaded regions indicate the 25th and 75th percentiles and the corresponding interquartile ranges. Faint background points show the individual measurements for reference.
    }
    \label{fig:pfe}
\end{figure*}

\begin{figure*}
\centering

\begin{subfigure}[t]{0.99\textwidth}
\centering
\includegraphics[width=\textwidth]{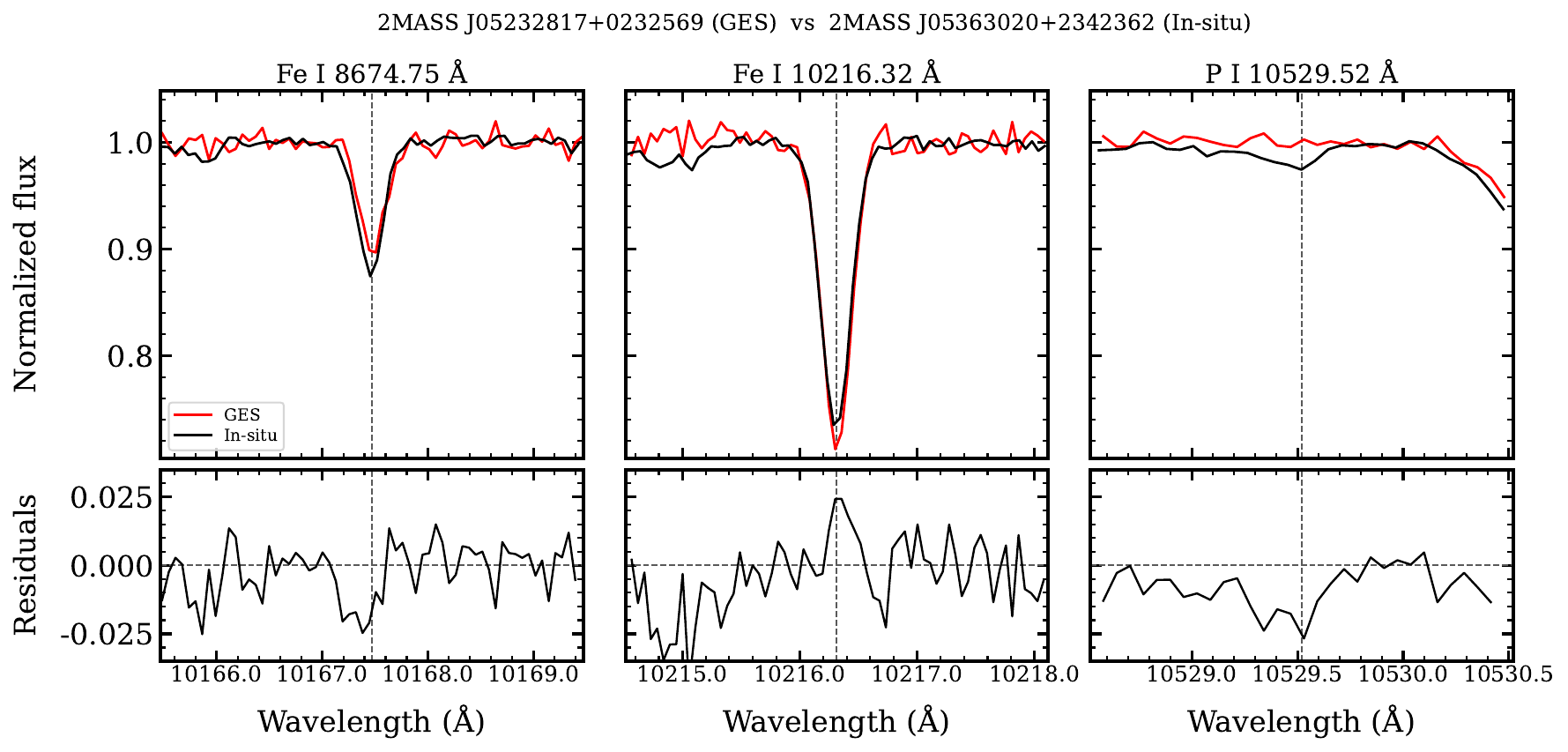}
\caption{}
\label{fig:pairs_fe_p_pair1}
\end{subfigure}

\vspace{0.5em}

\begin{subfigure}[t]{0.99\textwidth}
\centering
\includegraphics[width=\textwidth]{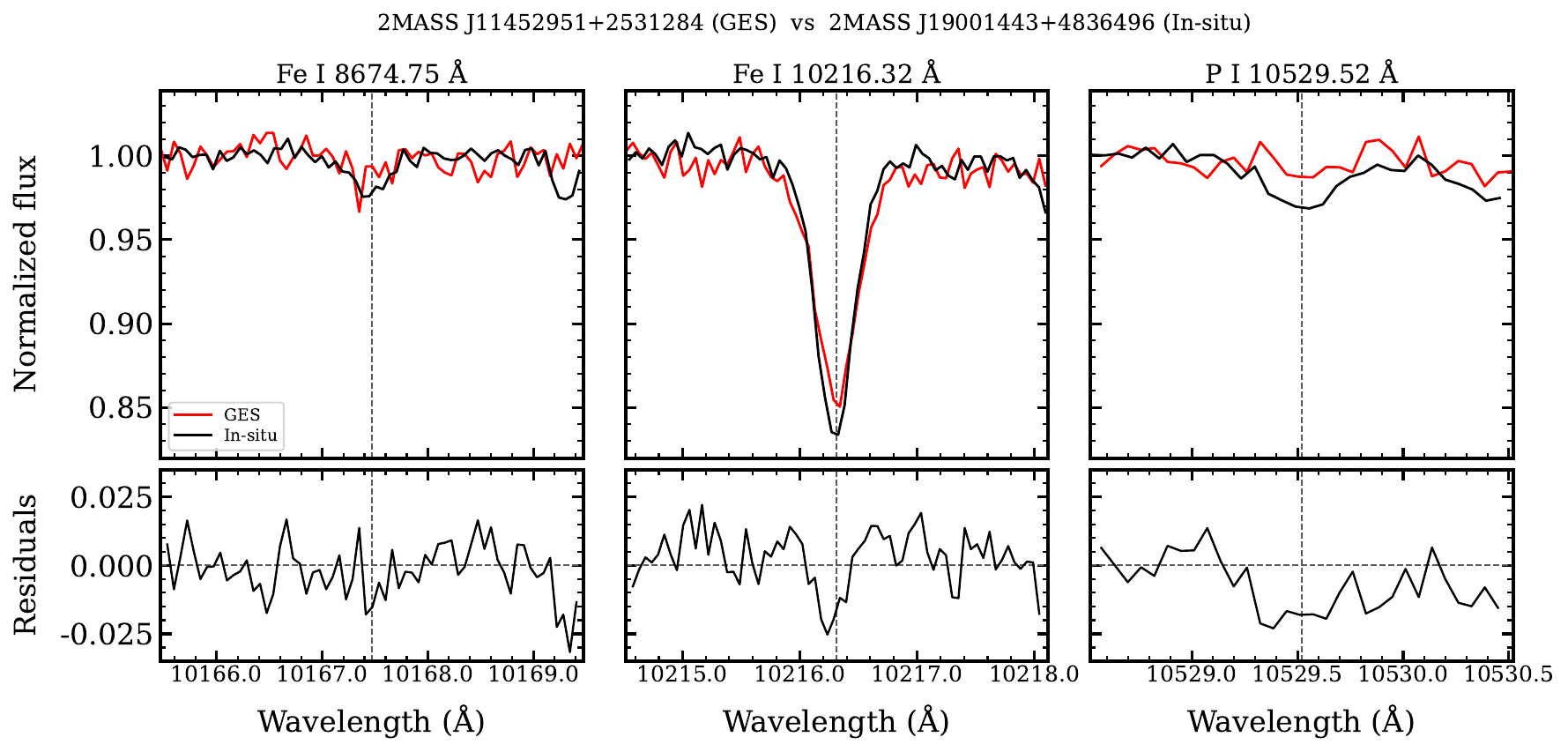}
\caption{}
\label{fig:pairs_fe_p_pair2}
\end{subfigure}

\caption{
Spectral comparison between matched GES and in-situ pairs. Panels (a) and (b) show continuum-normalized spectra for two independently matched GES--in-situ pairs, respectively: (a) 2MASS J05232817+0232569 ($T_{\rm eff}=4825$~K, $\log g=2.41$, [Fe/H]$=-0.82$, [P/Fe]$<-0.86$) -- 2MASS J05363020+2342362 ($T_{\rm eff}=4866$~K, $\log g=2.19$, [Fe/H]$=-0.86$, [P/Fe]$=0.19$), and (b) 2MASS J11452951+2531284 ($T_{\rm eff}=5317$~K, $\log g=2.83$, [Fe/H]$=-0.71$, \textbf{[P/Fe]$=-0.24$}) -- 2MASS J19001443+4836496 ($T_{\rm eff}=5294$~K, $\log g=2.91$, [Fe/H]$=-0.79$, [P/Fe]$=0.45$). Each panel includes two Fe~I lines, at 10167.47~\AA\ and 10216.32~\AA, and the P~I 10529.52~\AA\ line. The residuals shown below each spectral segment are defined as in-situ minus GES.
}
\label{fig:matched_pairs}
\end{figure*}


\begin{deluxetable*}{c c c c c c c c c c c c}
\tablewidth{0pt}
\tabletypesize{\scriptsize}
\tablecaption{Atmospheric Parameters and P Abundances 
\label{table::params_abuns1}}
\tablehead{
\colhead{Name} & \colhead{$T_{\rm eff}$} & \colhead{$\sigma$ $T_{\rm eff}$} & \colhead{$\log g$} & \colhead{$\sigma$ $\log g$} & \colhead{[Fe/H]} & \colhead{$\sigma$ [Fe/H]} & \colhead{$\xi$} & \colhead{$v\sin i$} & \colhead{$\sigma$ $v\sin i$} & \colhead{[P/Fe]} & \colhead{$\sigma$ [P/Fe]} \\
\colhead{} & \colhead{(K)} & \colhead{(K)} & \colhead{(dex)} & \colhead{(dex)} & \colhead{(dex)} & \colhead{(dex)} & \colhead{(km s${^{-1}}$)} & \colhead{(km s${^{-1}}$)} & \colhead{(km s${^{-1}}$)} & \colhead{(dex)} & \colhead{(dex)}
}
\startdata
2MASS J13251080+2900003 & 4177 & 6 & 1.23 & 0.03 & -1.01 & 0.01 & 1.66 & 3.73 & 0.02 & $<-0.12$ & - \\
2MASS J16580777+5950134 & 4280 & 5 & 1.40 & 0.04 & -1.05 & 0.01 & 1.66 & 3.70 & 0.02 & $<-0.35$ & - \\
2MASS J16224427+4010139 & 4820 & 10 & 2.41 & 0.01 & -0.92 & 0.02 & 1.53 & 3.09 & 0.25 & $<-0.53$ & - \\
2MASS J16441181+2850213 & 4468 & 9 & 1.69 & 0.03 & -0.69 & 0.01 & 1.65 & 3.71 & 0.03 & -0.14 & 0.12 \\
2MASS J06145350+4310216 & 4710 & 13 & 2.52 & 0.03 & -0.93 & 0.01 & 1.50 & 2.96 & 0.14 & -0.02 & 0.12 \\
2MASS J15411082+4641052 & 4420 & 9 & 1.52 & 0.04 & -1.26 & 0.01 & 1.66 & 3.64 & 0.01 & 0.19 & 0.13 \\
2MASS J11260646+5141177 & 5273 & 16 & 3.43 & 0.02 & -1.14 & 0.01 & 1.10 & 3.22 & 0.12 & 0.27 & 0.12 \\
2MASS J17105472+3011293 & 4727 & 10 & 1.99 & 0.02 & -0.82 & 0.01 & 1.61 & 4.04 & 0.07 & -0.33 & 0.17 \\
2MASS J12364724+4502213 & 4447 & 14 & 1.71 & 0.03 & -1.22 & 0.01 & 1.65 & 3.64 & 0.01 & 0.20 & 0.12 \\
2MASS J12360124+3712441 & 5436 & 9 & 3.77 & 0.03 & -1.03 & 0.01 & 1.18 & 3.14 & 0.16 & $<-0.81$ & - \\
2MASS J05232817+0232569 & 4825 & 11 & 2.41 & 0.01 & -0.82 & 0.01 & 1.53 & 6.86 & 0.04 & $<-0.86$ & - \\
2MASS J15541570+2613257 & 5223 & 13 & 2.51 & 0.02 & -1.20 & 0.01 & 1.50 & 6.87 & 0.03 & 0.28 & 0.06 \\
2MASS J10014456+2603279 & 4885 & 8 & 2.48 & 0.04 & -1.33 & 0.01 & 1.51 & 2.96 & 0.03 & $<0.06$ & - \\
2MASS J12231131+2534050 & 4267 & 8 & 1.40 & 0.04 & -1.06 & 0.01 & 1.66 & 3.66 & 0.01 & -0.06 & 0.23 \\
2MASS J12030299+1835113 & 4616 & 12 & 2.11 & 0.03 & -1.07 & 0.03 & 1.59 & 3.04 & 0.31 & $<-0.52$ & - \\
2MASS J15084730+4645268 & 5144 & 11 & 2.91 & 0.02 & -0.80 & 0.02 & 1.35 & 3.44 & 0.17 & -0.29 & 0.13 \\
2MASS J11525452+0537074 & 4462 & 10 & 1.62 & 0.03 & -1.06 & 0.01 & 1.65 & 3.98 & 0.08 & 0.53 & 0.08 \\
2MASS J11064160+4747350 & 4317 & 11 & 1.48 & 0.03 & -1.04 & 0.01 & 1.66 & 3.63 & 0.01 & 0.25 & 0.10 \\
2MASS J16450022+6038175 & 4768 & 16 & 2.36 & 0.02 & -0.99 & 0.01 & 1.54 & 3.01 & 0.02 & -0.11 & 0.12 \\
2MASS J11500463+5148330 & 4857 & 11 & 2.42 & 0.01 & -0.87 & 0.01 & 1.52 & 3.61 & 0.02 & -0.05 & 0.18 \\
2MASS J16032582+4458437 & 4355 & 7 & 1.49 & 0.03 & -0.91 & 0.01 & 1.66 & 4.02 & 0.06 & $<-0.43$ & - \\
2MASS J11061571+5048520 & 4646 & 10 & 2.20 & 0.03 & -1.06 & 0.02 & 1.58 & 3.65 & 0.31 & 0.51 & 0.03 \\
2MASS J07413830+0950417 & 5201 & 11 & 2.57 & 0.01 & -1.03 & 0.01 & 1.48 & 3.80 & 0.02 & -0.07 & 0.06 \\
2MASS J11452951+2531284 & 5317 & 12 & 2.83 & 0.02 & -0.71 & 0.01 & 1.39 & 7.89 & 0.08 & -0.24 & 0.09 \\
2MASS J13593613+4231356 & 4856 & 8 & 2.12 & 0.03 & -1.20 & 0.01 & 1.59 & 3.65 & 0.01 & $<-0.44$ & - \\
2MASS J13105608+3153249 & 4623 & 6 & 1.86 & 0.03 & -1.14 & 0.01 & 1.63 & 3.69 & 0.02 & 0.47 & 0.06 \\
2MASS J08165247+1653364 & 4809 & 11 & 2.31 & 0.03 & -0.92 & 0.01 & 1.55 & 3.69 & 0.02 & 0.06 & 0.01 \\
2MASS J08143249+5508193 & 4827 & 10 & 2.36 & 0.03 & -0.94 & 0.01 & 1.54 & 2.99 & 0.63 & 0.16 & 0.07 \\
2MASS J13443853+3758546 & 4534 & 4 & 1.71 & 0.03 & -1.23 & 0.02 & 1.65 & 3.64 & 0.23 & $<-0.12$ & - \\
2MASS J13020002+2649543 & 4881 & 9 & 2.42 & 0.03 & -1.24 & 0.02 & 1.53 & 3.46 & 0.16 & 0.29 & 0.10 \\
2MASS J09422004+3821054 & 5094 & 6 & 2.81 & 0.03 & -1.27 & 0.01 & 1.40 & 3.40 & 0.08 & -0.00 & 0.15 \\
2MASS J08003425+4902446 & 5143 & 9 & 3.00 & 0.02 & -1.11 & 0.01 & 1.32 & 3.07 & 0.04 & -0.20 & 0.16 \\
2MASS J07074390+6926207 & 4840 & 13 & 2.23 & 0.02 & -1.16 & 0.01 & 1.57 & 3.63 & 0.01 & 0.01 & 0.15 \\
2MASS J11443576+2532116 & 5996 & 14 & 4.34 & 0.01 & -0.86 & 0.01 & 1.32 & 3.07 & 0.04 & -0.32 & 0.16 \\
2MASS J05363020+2342362 & 4866 & 10 & 2.19 & 0.03 & -0.86 & 0.01 & 1.58 & 3.31 & 0.05 & 0.19  & 0.02 \\
2MASS J19001443+4836496 & 5294 & 11 & 2.91 & 0.02 & -0.79 & 0.01 & 1.35 & 6.85 & 0.02 & 0.45  & 0.02 \\
2MASS J00503320+0201150 & 4836 & 16 & 2.42 & 0.02 & -1.29 & 0.01 & 1.53 & 3.06 & 0.03 & 0.51 & 0.03 \\
2MASS J02504228+3947122 & 3998 & 13 & 0.94 & 0.05 & -1.09 & 0.04 & 1.66 & 6.38 & 1.26 & 0.57 & 0.07 \\
2MASS J18501537+4431571 & 4928 & 5  & 2.13 & 0.03 & -1.22 & 0.01 & 1.59 & 3.65 & 0.01 & 0.48 & 0.02 \\
2MASS J19574438+6832333 & 4710 & 9  & 2.15 & 0.03 & -0.75 & 0.01 & 1.59 & 3.63 & 0.01 & 0.36 & 0.05 \\
2MASS J22301231+0050124 & 4554 & 12 & 1.72 & 0.04 & -1.07 & 0.01 & 1.64 & 3.43 & 0.01 & 0.41 & 0.06 \\
2MASS J22593423+1356192 & 4712 & 8  & 2.15 & 0.03 & -0.88 & 0.01 & 1.59 & 3.61 & 0.01 & 0.46 & 0.03 \\
2MASS J23025061-0452242 & 5434 & 18 & 2.99 & 0.02 & -0.98 & 0.01 & 1.32 & 6.86 & 0.02 & 0.30 & 0.03 \\
2MASS J23052144-0636283 & 4648 & 8  & 2.05 & 0.01 & -0.88 & 0.07 & 1.61 & 3.64 & 1.12 & 0.62 & 0.06 \\
2MASS J19144986+3923282 & 4183 & 11 & 1.28 & 0.02 & -1.05 & 0.01 & 1.66 & 3.61 & 0.00 & 0.24 & 0.06 \\
2MASS J18002076+6230018 & 5242 & 11 & 2.85 & 0.01 & -0.56 & 0.02 & 1.38 & 6.04 & 0.72 & 0.31 & 0.03 \\
2MASS J21315463+0102038 & 3981 & 9 & 0.97 & 0.03 & -1.04 & 0.01 & 1.66 & 3.78 & 0.01 & 0.90 & 0.05 \\
2MASS J21393291-0719329 & 5426 & 16 & 3.01 & 0.02 & -0.86 & 0.01 & 1.31 & 6.88 & 0.02 & 0.93 & 0.02 \\
2MASS J21522027-0759285 & 4574 & 18 & 1.94 & 0.03 & -1.31 & 0.01 & 1.62 & 3.03 & 0.01 & 1.50 & 0.03 \\
2MASS J23054800-0645383 & 4761 & 10 & 2.02 & 0.03 & -1.15 & 0.01 & 1.61 & 3.79 & 0.01 & 0.82 & 0.02 \\
2MASS J23182097+3506090 & 4694 & 14 & 2.05 & 0.03 & -1.26 & 0.01 & 1.61 & 2.75 & 0.00 & 0.90 & 0.03 \\
2MASS J03201313-0811175 & 4580 & 7 & 2.04 & 0.02 & -1.14 & 0.01 & 1.61 & 2.99 & 0.93 & 0.76 & 0.03 \\
2MASS J03541229+0922331 & 5424 & 16 & 2.94 & 0.02 & -1.19 & 0.01 & 1.34 & 6.89 & 0.01 & 1.11 & 0.02 \\
\enddata
\tablecomments{The first 34 entries correspond to GES targets, while the final 19 entries correspond to in-situ targets.}
\end{deluxetable*}

\section{Results} \label{sec:sec4}

The left panel of Figure~\ref{fig:pfe} shows [P/Fe] as a function of [Fe/H] for both the GES and in-situ stellar populations. Circles indicate abundance detections, while downward-pointing triangles denote upper limits. Black and gray symbols represent in-situ stars from \citet{Gakis2026} and this work, respectively, whereas red symbols correspond to GES stars. The 19 newly observed in-situ stars extend the reference sample toward lower [Fe/H], allowing a more direct comparison with GES at similar metallicities. We restrict the comparison to the homogeneously analyzed in-situ sample from this work and \citet{Gakis2026} rather than incorporating all available literature measurements, in order to minimize systematic offsets arising from different analysis techniques and abundance scales.

The right panel of Figure 4 shows the median [P/Fe] as a function of [Fe/H] for the GES (red) and in-situ (black) samples. We employ constrained B-spline (COBS) quantile regression using the \texttt{cobs} package \citep{Ng2025} in R. For each population, we independently fit the 25th, 50th, and 75th percentiles using quadratic B-splines with automatic knot selection, considering only abundance detections. The resulting curves trace the median abundance trends, while the interquartile ranges characterize the metallicity-dependent abundance spread. The in-situ population shows an overall increase in [P/Fe] toward lower metallicity, with considerably more scatter below [Fe/H] $\sim-0.8$. In this regime, several stars exhibit enhanced phosphorus abundances, with some reaching [P/Fe] $>1.0$. At the lowest metallicity, one star has a near-solar [P/Fe] abundance. The small number of stars and large abundance spread make the trend uncertain at these metallicities. Across the metallicity range where the two samples overlap well, $-1.0 \lesssim \mathrm{[Fe/H]} \lesssim -0.6$, the inferred GES median remains systematically below that of the in-situ population, with differences of several tenths of a dex. The interquartile ranges of the two populations also exhibit relatively little overlap across this metallicity range. Toward lower metallicity, [P/Fe] in GES reaches values near [P/Fe] $\sim0.2$--$0.3$ at [Fe/H] $\lesssim-1.0$, while the in-situ \textbf{median trend remains higher}. The available GES measurements do not extend to sufficiently low metallicities to determine whether the increasing [P/Fe] trend eventually turns over or reaches a plateau.
To examine the intrinsic star-to-star scatter in [P/Fe], we divided the sample into 0.15 dex metallicity bins and modeled the abundance distribution in each bin as a Gaussian with an unknown mean and intrinsic dispersion. For each star, the intrinsic dispersion and its individual [P/Fe] measurement uncertainty were added in quadrature. We sampled the posterior distributions of the model parameters using the MCMC sampler \texttt{emcee} \citep{emcee}, adopting 32 walkers and 6000 steps per walker and discarding the first 1500 steps as burn-in. The inferred intrinsic dispersion in the in-situ population generally increases toward lower metallicity, from approximately $0.12$ dex in the $-0.65<\mathrm{[Fe/H]}<-0.50$ bin to $0.15$, $0.26$, $0.25$, and $0.36$ dex in successive bins toward lower [Fe/H], although the lowest-metallicity bin contains only four stars and has a broad credible interval. GES shows intrinsic dispersions of approximately $0.20$, $0.30$, $0.20$, and $0.12$ dex across the four bins from lowest to highest metallicity, respectively, without a clear monotonic trend. However, the smaller sample size limits our ability to establish a metallicity dependence. The inferred intrinsic dispersion after accounting for the individual abundance uncertainties suggests that at least part of the observed scatter reflects genuine star-to-star abundance variations rather than solely the increasing difficulty of measuring the P line. This behavior is consistent with chemical inhomogeneity at low metallicity, where finite sampling of supernova yields and incomplete mixing of the interstellar medium can produce enhanced abundance scatter \citep[e.g.,][]{Griffith2023,Escala2018}.

\begin{figure*}
\centering
\includegraphics[width=0.99\textwidth]{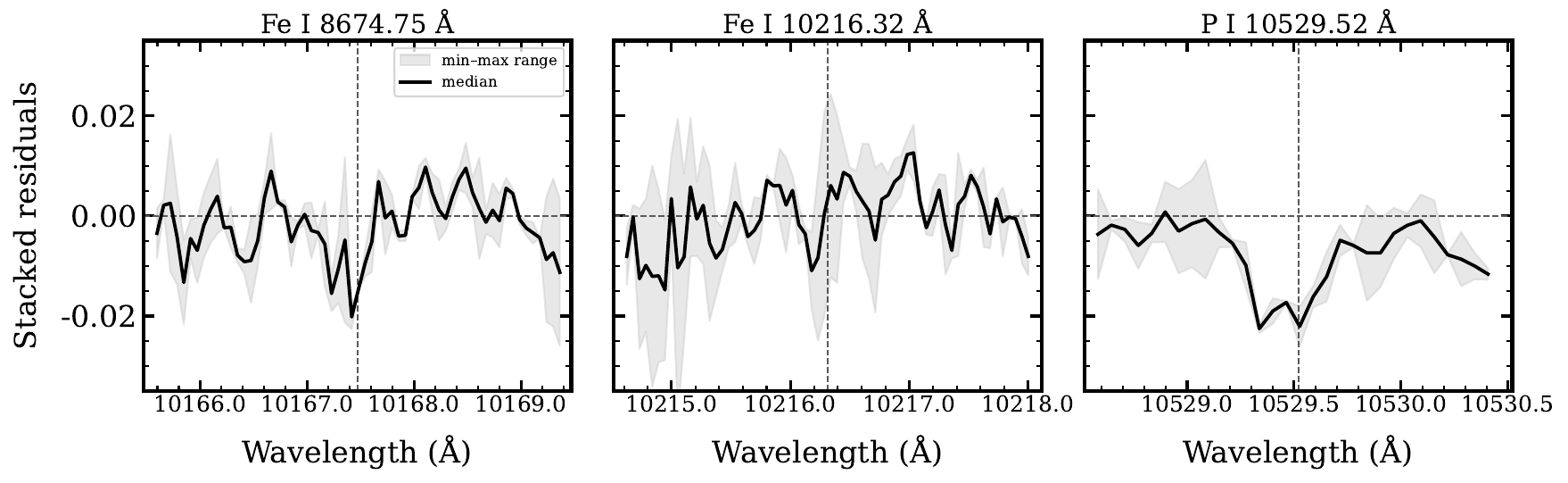}
\caption{
Stacked residuals for the twin GES--in-situ pairs shown in Figure~\ref{fig:matched_pairs}, defined as in-situ minus GES. The three panels show the Fe~I 10167.47~\AA, Fe~I 10216.32~\AA, and P~I 10529.52~\AA\ regions used in the pairwise comparison. The solid curve shows the median residual, and the shaded region marks the range spanned by the two pairs. The vertical dashed lines indicate the line centers.
}
\label{fig:stacked_residuals_pairs}
\end{figure*}

To further assess whether GES stars are underabundant in P relative to in-situ stars at similar [Fe/H], we performed direct star-by-star comparisons, independently of the synthetic spectral fitting used to derive the abundances. Figure~\ref{fig:matched_pairs} presents two GES--in-situ stellar pairs, with each GES star individually matched to an in-situ counterpart within 250 K in $T_{\rm eff}$, 0.25 dex in $\log g$, and 0.1 dex in [Fe/H]. The pairs shown are (GES--in-situ): 2MASS J05232817+0232569 -- 2MASS J05363020+2342362 (Figure~\ref{fig:matched_pairs}a) and 2MASS J11452951+2531284 -- 2MASS J19001443+4836496 (Figure~\ref{fig:matched_pairs}b). Each panel compares two Fe~I lines (10167.47 and 10216.32~\AA) and the P~I 10529.52~\AA\ line for the matched pair, with the corresponding residuals shown below each spectral segment. The Fe lines show broadly similar profiles, with modest differences in line depth between paired stars. Such differences are expected to be more apparent for stronger lines, where even small differences in metallicity or stellar parameters can produce larger flux residuals. In contrast, the P I feature is consistently weaker in the GES stars than in their in-situ counterparts. Despite uncertainties in continuum placement, the weaker P absorption in GES is apparent directly in the observed spectra, independently of the synthetic spectral fitting and abundance determination procedures. 

Figure~\ref{fig:stacked_residuals_pairs} shows the residuals stacked across the two matched pairs for the same spectral regions, defined as in-situ minus GES. The Fe line residuals are largely consistent with the local spectral scatter and vary in sign across the profiles, without showing a coherent feature at the line centers. In contrast, the stacked residual around the P~I line shows a coherent negative feature near the line center, indicating stronger absorption in the in-situ spectra. 
These controlled comparisons support the interpretation that the [P/Fe] deficit observed in GES stars is real and is not driven by systematic effects.

\section{Discussion} \label{sec:sec4.2}

The lower [P/Fe] sequence observed in GES offers insight into P enrichment in dwarf-galaxy environments. Since P is thought to be produced primarily in massive stars and released through core-collapse supernovae \citep{Woosley1995,Clayton2003}, [P/Fe] is expected to remain relatively high while enrichment is dominated by these events, before decreasing as Type Ia supernovae contribute increasing amounts of Fe \citep[e.g.,][]{Das2020,Sanders2025}. 
The observed increase in [P/Fe] toward lower metallicity in both populations, although less certain for GES given the limited number of stars, is broadly consistent with this expectation and with the $\alpha$-like behavior of P. We note, however, that the P abundances show considerable scatter at the lowest metallicities. The generally lower [P/Fe] values in GES at fixed [Fe/H] may indicate differences in the chemical enrichment histories of the two populations.
The similar metallicity dependence suggests that P follows broadly similar nucleosynthetic pathways in both populations, although their different abundance levels point to distinct enrichment histories.


Phosphorus is essential for Earth-like life, with phosphate (PO$_4^{3-}$) playing important structural and energetic roles, and often acts as a limiting factor. 
The possible implications of lower P abundances in GES for planetary habitability depend, however, on the conditions under which planets form and evolve.
We focus primarily on the metallicity range where both stellar samples are well populated and directly comparable ($-1.2 \lesssim \mathrm{[Fe/H]} \lesssim -0.6$), since planet occurrence at substantially lower metallicities remains observationally uncertain and is likely suppressed for several planet populations \citep{Johnson2012,Adibekyan2019}.
The first constraint concerns the formation and architecture of planetary systems in dwarf-galaxy environments. Gas giant planets are known to occur more frequently around metal-rich stars \citep{Gonzalez1997,Santos2001,Santos2004,FischerValenti2005,UdrySantos2007,Johnson2010,Petigura2018,Adibekyan2019}. For smaller planets, the dependence on metallicity is weaker, with small planets observed across a broad metallicity range \citep{Ghezzi2010,Sousa2011,Buchhave2012,Buchhave2014,Schlaufman2015,Petigura2018,Zhu2019}. However, recent work suggests a possible suppression or ``metallicity cliff'' for close-in super-Earths in the range $-0.75 < \mathrm{[Fe/H]} < -0.5$ \citep{Boley2024}. Multi-planet systems have also been reported to depend on stellar metallicity \citep[e.g.,][]{BashiZucker2019}, although observational biases may contribute to this trend. At lower [Fe/H], some planet-hosting stars exhibit enhanced $\alpha$-element abundances \citep{Adibekyan2012a,Adibekyan2012b,Rodriguez2026}, although this may reflect the chemical enrichment histories of their parent Galactic populations. Dwarf galaxies such as the GES progenitor typically have lower average [Fe/H] and different chemical enrichment histories than the Milky Way. While rocky planets may still form in such environments, their occurrence remains poorly constrained. Combining measurements of stellar abundances, including P, with continued exoplanet surveys could help establish how planetary populations and their compositions vary across different Galactic environments.

The second constraint concerns the relationship between stellar abundances and planetary composition. Stellar photospheric abundances provide first-order constraints on the composition of planet-building material, particularly through the relative abundances of refractory and major rock-forming elements \citep[e.g.,][]{Bond2010,Thiabaud2015,HinkelUnterborn2018,Hinkel2020}. This approach assumes an approximate correspondence between stellar and planetary elemental ratios, such as Fe/Mg and Si/Mg, rather than a direct one-to-one relationship for all elements \citep{Schulze2021}. In the Solar System, the relative abundances of major rock-forming elements in the Sun, CI chondrites, Earth, and Mars, and likely Venus, are broadly consistent, providing support for this assumption \citep{Lodders2003}. Similar conclusions have been drawn from studies of polluted white dwarfs, which provide constraints on the compositions of extrasolar planetary material \citep[e.g.,][]{Bonsor2021}. However, planetary processes such as giant impacts, mantle stripping, and atmospheric or volatile loss can modify planetary compositions relative to their natal material \citep{Schulze2021}. Thus, stellar abundances are best interpreted as first-order approximations rather than exact predictors of planetary composition, particularly for more volatile elements.

Stellar [P/Fe] may therefore provide an initial indication of the relative P inventory in planet-building material. As a moderately volatile element, P can be incorporated into solid material during protoplanetary disk cooling \citep{Lodders2003}, although comparisons between protosolar and bulk-Earth abundances indicate that P is moderately depleted in Earth relative to the Sun \citep{Wang2019}. Importantly, bulk planetary P does not translate directly into biologically available P. During planetary differentiation, a significant fraction of the initial P inventory can partition into the metallic core \citep{McDonough2003,StewartSchmidt2007}. For Earth, approximately 90\% of the total P inventory is estimated to reside in the core \citep{McDonough2003}. The remaining P is distributed within the silicate Earth, including crustal phosphate minerals such as the apatite group, from which weathering and dissolution can release phosphate into surface environments where it becomes available for biological processes \citep{Walton2023}. Thus, the initial bulk planetary P inventory places an upper limit on the amount of P potentially accessible outside the core, while subsequent surface geological processes regulate its biological availability. Lower initial P abundances could therefore reduce the amount of P available at planetary surfaces, although the extent of this reduction depends on planetary differentiation and subsequent geological processes \citep{Hinkel2020}.
The lower [P/Fe] ratios measured in GES indicate that planets formed from material with similar chemical abundances could have inherited less P relative to Fe than planets formed in the in-situ Milky Way. Whether this difference would translate into lower biologically available P depends on planetary differentiation and surface geochemistry, which cannot be constrained by our stellar measurements alone. Nevertheless, the observed abundance differences suggest that the chemical enrichment history of a galaxy may influence the initial elemental inventories of its planets.



\section{Conclusions} \label{sec:sec5}

The (extra)galactic distribution of elements, particularly those essential for life such as P, is important for understanding both the chemical evolution of stellar populations and the elemental inventories available to forming planetary systems. P abundances can therefore provide constraints on the enrichment history of accreted systems while also informing studies of planetary habitability. In this work, we investigated whether the GES progenitor experienced a different P-enrichment history from the in-situ Milky Way. We present the first homogeneous measurements of P abundances in GES stars and compare them to an in-situ Milky Way reference sample.

We find that GES stars exhibit lower [P/Fe] ratios than the in-situ population over the metallicity range where the two samples overlap, particularly at the higher-metallicity end of the GES sequence ($-1.0 \lesssim \mathrm{[Fe/H]} \lesssim -0.6$). 
Toward lower metallicities, [P/Fe] in GES generally increases, although the limited number of measurements prevents a firm characterization of the trend. The difference in [P/Fe] suggests that the GES progenitor experienced a different chemical enrichment history from the in-situ Milky Way. 

This behavior is consistent with expectations for dwarf-galaxy chemical evolution. Differences in star-formation history, earlier relative Fe enrichment from Type Ia supernovae, stronger galactic outflows, and less efficient metal retention in low-mass systems can reduce the relative buildup of elements produced predominantly in massive stars. The smaller number of enrichment events at early times may also contribute to the increased scatter observed at low metallicities. The lower [P/Fe] ratios in GES may therefore reflect differences in enrichment timescales and metal retention relative to the in-situ Milky Way. These differences may also affect the P inventories of planets formed in GES-like environments, although the connection between stellar abundances and planetary composition remains uncertain. If less P is incorporated into planet-forming material, this could ultimately influence its availability for biological processes. 

\smallskip

\section*{Acknowledgements}

We thank the anonymous referee for constructive feedback on the manuscript. DG thanks Carlos Jurado, Zoe Hackshaw, Kaleo Toguchi-Tani and William Cochran for useful discussions that helped improve this work. KH and DG are partially supported by US National Science Foundation (NSF) GLOW grant: 2407975 and NSF AST-2407975. KH acknowledges support from the Wootton Center for Astrophysical Plasma Properties, a U.S. Department of Energy NNSA Stewardship Science Academic Alliance Center of Excellence supported under award numbers DE-NA0003843 and DE-NA0004149, from the United States Department of Energy under grant DE-SC0010623. This work was partly developed at the Scilog - Search For Life sponsored by the Research Corporation and was performed in in part at the Aspen Center for Physics, which is supported by National Science Foundation grant PHY-2210452. NRH would like to thank Joseph Schulze for his useful insights into planetary processing and interiors.

These results are based on observations obtained with the Habitable-zone Planet Finder Spectrograph on the HET. The HPF team acknowledges support from NSF grants AST-1006676, AST-1126413, AST-1310885, AST-1517592, AST-1310875, ATI 2009889, ATI-2009982, AST-2108512, and the NASA Astrobiology Institute (NNA09DA76A) in the pursuit of precision radial velocities in the NIR. The HPF team also acknowledges support from the Heising-Simons Foundation via grant 2017-0494. We acknowledge the Texas Advanced Computing Center (TACC) at The University of Texas at Austin for providing high performance computing, visualization, and storage resources that have contributed to the results reported within this paper.

This research has made use of the NASA Astrophysics Data System Bibliographic Services, and this research has made use of the SIMBAD database, operated at CDS, Strasbourg, France. This publication makes use of data products from the Two Micron All Sky Survey, which is a joint project of the University of Massachusetts and the Infrared Processing and Analysis Center/California Institute of Technology, funded by the National Aeronautics and Space Administration and the National Science Foundation.

Funding for the Sloan Digital Sky Survey IV has been provided by the Alfred P. Sloan Foundation, the U.S. Department of Energy Office of Science, and the Participating Institutions. SDSS acknowledges support and resources from the Center for High-Performance Computing at the University of Utah. The SDSS web site is www.sdss4.org.

SDSS is managed by the Astrophysical Research Consortium for the Participating Institutions of the SDSS Collaboration including the Brazilian Participation Group, the Carnegie Institution for Science, Carnegie Mellon University, Center for Astrophysics | Harvard \& Smithsonian (CfA), the Chilean Participation Group, the French Participation Group, Instituto de Astrofísica de Canarias, The Johns Hopkins University, Kavli Institute for the Physics and Mathematics of the Universe (IPMU) / University of Tokyo, the Korean Participation Group, Lawrence Berkeley National Laboratory, Leibniz Institut für Astrophysik Potsdam (AIP), Max-Planck-Institut für Astronomie (MPIA Heidelberg), Max-Planck-Institut für Astrophysik (MPA Garching), Max-Planck-Institut für Extraterrestrische Physik (MPE), National Astronomical Observatories of China, New Mexico State University, New York University, University of Notre Dame, Observatório Nacional / MCTI, The Ohio State University, Pennsylvania State University, Shanghai Astronomical Observatory, United Kingdom Participation Group, Universidad Nacional Autónoma de México, University of Arizona, University of Colorado Boulder, University of Oxford, University of Portsmouth, University of Utah, University of Virginia, University of Washington, University of Wisconsin, Vanderbilt University, and Yale University.

This work has made use of data from the European Space Agency (ESA) mission
{\it Gaia} (\url{https://www.cosmos.esa.int/gaia}), processed by the {\it Gaia}
Data Processing and Analysis Consortium (DPAC,
\url{https://www.cosmos.esa.int/web/gaia/dpac/consortium}). Funding for the DPAC
has been provided by national institutions, in particular the institutions
participating in the {\it Gaia} Multilateral Agreement. This research has made use of the VizieR catalog access tool, CDS, Strasbourg, France. The original description of the VizieR service was published in \cite{vizier}.

\software{\texttt{Turbospectrum} \citep{turbospectrum}, \texttt{scipy} \citep{scipy}, \texttt{numpy} \citep{numpy}, \texttt{matplotlib} \citep{Matplotlib}, \texttt{pandas} \citep{pandas}, \texttt{astropy} \citep{2013A&A...558A..33A,2018AJ....156..123A,2022ApJ...935..167A}, 
\texttt{gala} \citep{gala}, 
\texttt{emcee} \citep{emcee}, \texttt{muler} \citep{muler}, \texttt{linemake} \citep{linemake}, \texttt{dustmaps} \citep{Green2019}, \texttt{iSpec} \citep{Blanco-Cuaresma2014,Blanco-Cuaresma2019}, \texttt{Goldilocks} HPF Pipeline.}

\bibliography{ref}{}
\bibliographystyle{aasjournalv7}



\end{document}